\documentclass[11pt]{article}
\usepackage[T1]{fontenc}
\usepackage[letterpaper,textwidth=5.7in,textheight=9.1in]{geometry}
\usepackage{amsmath}
\usepackage{newtxtext,newtxmath}
\usepackage{graphicx,xcolor,booktabs,microtype}
\usepackage[font=small,labelfont=bf]{caption}
\usepackage[round]{natbib}
\setcitestyle{aysep={}}
\usepackage[colorlinks,allcolors=blue!55!black]{hyperref}
\DeclareMathAlphabet{\mathsfbi}{T1}{phv}{b}{it}
\newcommand{\St}{\mathrm{St}}
\newcommand{\Rey}{\mathit{Re}}

\newcommand{\ii}{\mathrm{i}}
\newcommand{\Amp}{\mathcal{A}}
\hypersetup{pdftitle={Snaking and multistability of vortex-pairing fronts in a forced jet},pdfauthor={Sicheng He}}

\title{Snaking and multistability of vortex-pairing fronts\\ in a forced jet}
\author{Sicheng He\\[2pt]
\small University of Tennessee, Knoxville, TN 37996, USA\\
\small\href{mailto:sicheng@utk.edu}{sicheng@utk.edu}}
\date{}

\begin{document}
\maketitle

\begin{abstract}
In simulations of a periodically forced jet, the location where successive vortex rings merge can drift for hundreds of forcing periods without showing whether the jet eventually selects a unique pairing location.
Using time-spectral continuation of the axisymmetric Navier--Stokes equations, we follow the branch of paired states born when the unpaired vortex street undergoes period doubling at a critical Reynolds number $\Rey_c$.
The branch snakes as the front separating the unpaired and paired streets moves upstream.
Paired solutions persist to about 0.15\,\% below $\Rey_c$.
Within this narrow interval, six paired states coexist at one Reynolds number with the stable unpaired street: three of them are stable, with pairing locations spanning more than four jet diameters, and three are unstable.
Thus the initial disturbance can determine where rings merge under identical sustained forcing.
On an unstable state the growing Floquet mode displaces the front along the branch, with an e-folding time of about 500 forcing periods, which helps explain why direct simulations near the threshold did not settle.
Spectral-element simulations with Nek5000 recover two attracting fronts and the intervening unstable front, within 0.13 jet diameters of the time-spectral branches at equal $\Rey-\Rey_c$.
\end{abstract}

\section{Introduction}\label{sec:intro}
A laminar jet forced at its nozzle at a single frequency rolls up into a street of ring vortices.
Successive rings can merge in pairs \citep{ZamanHussain1980} through a resonance between the fundamental and its subharmonic \citep{HoHuang1982,Monkewitz1988,Nekkanti2025}, a secondary instability that can be absolute in a row of Stuart vortices \citep{BrancherChomaz1997}.
Experiments have found stable single and double pairing \citep{BrozeHussain1994} and hysteresis between aperiodically modulated and double pairing \citep{BrozeHussain1996}.

\begin{figure}
\centering
\includegraphics[width=\linewidth]{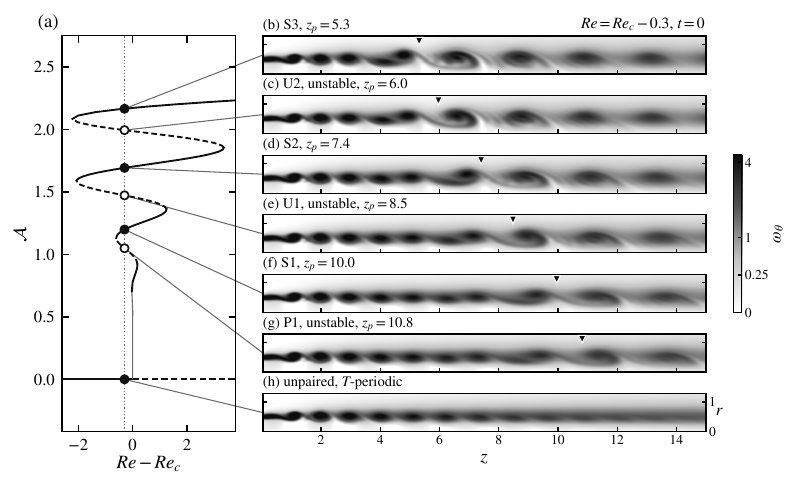}
\caption{Seven states at $\Rey=\Rey_c-0.30$ (L1, $N=14$).
(a) At the dotted line, $\Amp$ (\ref{eq:amp}) takes one zero and six non-zero values.
Solid lines and filled circles indicate stability, dashed lines and open circles instability.
The thin grey segment is unclassified (\S\,\ref{sec:snake}).
Near onset the branch is almost vertical: $\Rey$ stays within $1.1\times10^{-4}$ of $\Rey_c$ up to $\Amp=0.36$.
(b--g) Representative fields, interpolated to the same $\Rey-\Rey_c$.
(h) The smallest-amplitude orbit near onset ($\Amp=0.004$) represents the unpaired street.
Shading shows positive azimuthal vorticity at one forcing phase on a square-root scale for $r>0$.
Triangles mark $z_p$ (\ref{eq:zp}).}
\label{fig:cut}
\end{figure}

\citet{ShaabaniArdali2019} traced pairing in an axisymmetric jet with 5\,\% inflow forcing at Strouhal number $\St_D=0.6$ to a subharmonic Floquet multiplier of the unpaired street crossing $-1$ at $\Rey_c=1371$.
\citet{Frantz2023} found 1371.18.
In the direct simulations of \citet{ShaabaniArdali2019}, pairing persisted at $\Rey=1400$ and disappeared at 1350, but at 1360, 1372 and 1375 the pairing location still moved downstream after several hundred forcing periods (their \S\,3.4.1).
Time-delayed feedback recovers the unstable unpaired orbit from the paired state \citep{ShaabaniArdali2017}, and the subharmonic response of the unpaired orbit has been analysed \citep{PadovanRowley2022,Bongarzone2026} and controlled \citep{PadovanRowley2024}.
A weak subharmonic forcing can induce pairing even where the unpaired street is linearly stable \citep{PadovanRowley2022}.
Under single-frequency forcing alone, the simplest outcome of the period doubling would be one pairing location at each Reynolds number above the threshold and no sustained pairing below it, with the drift no more than slow convergence near onset.
Whether the jet behaves in this way is not known, because the paired states have been computed only by time marching and their branch has not been followed.

Here we follow this branch and find otherwise: the same jet can sustain pairing at several locations, below the threshold as well as above it, and a jet started between two of them can take thousands of periods to settle.
We compute the paired orbits by time-spectral Newton iteration \citep{Hall2002} and follow their branch through folds \citep{Keller1977}, so that unstable orbits are found as readily as stable ones.
The branch snakes (figure~\ref{fig:cut}) as the front between the unpaired street upstream and the paired street downstream moves.
We are unaware of an earlier report of such a front resting at several locations in an open flow.
Even this simple setting, a laminar axisymmetric jet forced at a single frequency, is thus strongly multistable: at one Reynolds number just below the threshold we find seven periodic states, four stable and three unstable.
Near the threshold the Reynolds number and the forcing therefore do not determine where the rings merge, because the history of the flow can shift the merger by several diameters.

\section{Forced axisymmetric jet}\label{sec:jet}
We follow the configuration of \citet{ShaabaniArdali2019} (their \S\,3.1): incompressible axisymmetric flow without swirl, lengths scaled by the jet diameter $D$, velocities by the inlet centreline velocity $U_0$, $\Rey=U_0D/\nu$.
The inlet velocity is
\begin{equation}
u(r,0,t)=\tfrac12\left[1-\tanh\left(\frac{r-1/(4r)}{4\theta_0}\right)\right]\left(1+A\cos\omega t\right),\quad v=0,
\label{eq:inlet}
\end{equation}
with $\theta_0=0.025$, forcing period $T=2\pi/\omega$ and $\St_D=\omega/2\pi$.
The forcing has $A=0.05$ and $\St_D=0.6$.
The radial velocity vanishes on the axis.
At the outlet and $r=5$, pressure and the normal derivatives of both velocities vanish to approximate stress-free boundaries.

\section{Computing periodic orbits and their stability}\label{sec:methods}
Periodic orbits are computed in two ways: by a time-spectral method, which also gives their Floquet exponents and follows their branches (\S\,\ref{sec:ts}), and by time marching and shooting, which are free of its temporal truncation (\S\,\ref{sec:nekmethod}).
The code was developed with the assistance of an AI tool (see Use of AI).

\subsection{Time-spectral orbits, Floquet exponents and continuation}\label{sec:ts}
The equations are discretised by finite volumes on a staggered tensor grid in $(z,r)$.
A smooth upwind switch in the QUICK interpolation \citep{Leonard1979} makes the residual differentiable, allowing exact Jacobian assembly by coloured forward-mode differentiation \citep{Gebremedhin2005}.
The state $\boldsymbol{q}$ contains the discrete velocity $\boldsymbol{u}$ and pressure.
With $\mathsfbi{M}$ the mass matrix (zero for the continuity equation, which has no time derivative) and $\boldsymbol{f}(\boldsymbol{q},t)$ the discrete right-hand side, which also depends on a parameter $\mu$, an orbit, whose period is denoted by $T$ in this section, satisfies at $N$ instants $t_k=kT/N$, $k=0,\dots,N-1$,
\begin{equation}
\boldsymbol{r}_k=\frac{2\pi}{NT}\sum_{j=0}^{N-1}\;\sum_{|m|<N/2}\ii m\,\mathrm{e}^{2\pi\ii m(k-j)/N}\,\mathsfbi{M}\boldsymbol{q}_j-\boldsymbol{f}(\boldsymbol{q}_k,t_k)=\boldsymbol{0},
\label{eq:ts}
\end{equation}
where the sums differentiate the Fourier interpolant through the $N$ states in time.
We solve the time-spectral system (\ref{eq:ts}) by preconditioned Newton--Krylov iteration \citep[cf.][]{He2021}.
The GMRES preconditioner is block circulant \citep[cf.][\S\,3.3.3]{Moulin2020}: it uses a fast Fourier transform over the instants and one sparse LU factorisation per harmonic of the Jacobian averaged over the instants.

The stability of an orbit is determined by Floquet analysis.
A perturbation $\mathrm{e}^{\lambda t}\hat{\boldsymbol{q}}(t)$ of an orbit $\boldsymbol{q}(t)$, with $\hat{\boldsymbol{q}}$ periodic over $T$, has Floquet exponent $\lambda$ if
\begin{equation}
\mathsfbi{M}\frac{\mathrm{d}\hat{\boldsymbol{q}}}{\mathrm{d}t}+\lambda\,\mathsfbi{M}\hat{\boldsymbol{q}}=\mathsfbi{J}(t)\,\hat{\boldsymbol{q}},\qquad
\mathsfbi{J}(t)=\frac{\partial\boldsymbol{f}}{\partial\boldsymbol{q}}\bigl(\boldsymbol{q}(t),t\bigr),
\label{eq:floq}
\end{equation}
and on the instants of (\ref{eq:ts}), with $\hat{\boldsymbol{q}}^{(N)}=(\hat{\boldsymbol{q}}_0,\dots,\hat{\boldsymbol{q}}_{N-1})$ and $\mathsfbi{J}_k=\mathsfbi{J}(t_k)$, (\ref{eq:floq}) becomes the generalised eigenvalue problem \citep[cf.][equation~(6.12)]{Moulin2020}
\begin{equation}
\bigl[\operatorname{blockdiag}(\mathsfbi{J}_k)-\mathsfbi{D}\otimes\mathsfbi{M}\bigr]\,\hat{\boldsymbol{q}}^{(N)}=\lambda\,(\mathsfbi{I}\otimes\mathsfbi{M})\,\hat{\boldsymbol{q}}^{(N)},
\label{eq:floqts}
\end{equation}
with $\mathsfbi{D}$ the matrix of the Fourier derivative in (\ref{eq:ts}), so that the left-hand matrix is the negative of the space--time Jacobian of (\ref{eq:ts}).
Problem (\ref{eq:floqts}) is solved by shift-invert Arnoldi, and the multipliers are $\mathrm{e}^{\lambda T}$.

To enter a branch that bifurcates from a known orbit we use amplitude continuation \citep{Thomas2002,He2023}.
We prescribe the projection $\langle\boldsymbol{\phi},\boldsymbol{q}^{(N)}\rangle=a\ne0$ and solve for $\mu$ along with the orbit.
Floquet analysis (\ref{eq:floqts}) can locate the bifurcation and provide the critical mode as the initial $\boldsymbol{\phi}$, which is then updated from the preceding orbit on the branch.
To resolve folds we switch to pseudo-arclength continuation \citep{Keller1977}, with the normalised secant $(\boldsymbol{\tau}_q,\tau_\mu)$ through the last two orbits.
We require the step from the last solution $(\tilde{\boldsymbol{q}}^{(N)},\tilde{\mu})$ to project onto this secant with length $\Delta s$,
\begin{equation}
\boldsymbol{r}(\boldsymbol{q}^{(N)};\mu)=\boldsymbol{0},\qquad
\langle\boldsymbol{\tau}_q,\boldsymbol{q}^{(N)}-\tilde{\boldsymbol{q}}^{(N)}\rangle+\tau_\mu\,(\mu-\tilde{\mu})=\Delta s,
\label{eq:arc}
\end{equation}
where $\boldsymbol{q}^{(N)}$ collects the $N$ states and $\boldsymbol{r}$ the $N$ residuals in (\ref{eq:ts}).

\subsection{Time marching and shooting}\label{sec:nekmethod}
The same semi-discrete equations are integrated by a third-order strong-stability-preserving Runge--Kutta scheme with a pressure projection at each stage.
Shooting solves $\boldsymbol{u}(T;\boldsymbol{u}_0,\mu)=\boldsymbol{u}_0$ by Newton--GMRES for the parameter $\mu$ and the initial velocity $\boldsymbol{u}_0$, which determines the pressure.
As in amplitude continuation, the projection of $\boldsymbol{u}_0$ onto a given direction is held fixed.
Each finite-difference Jacobian--vector product costs one integration over $T$.
For an independent discretisation we use the spectral-element code Nek5000 with the nekStab toolbox \citep{Frantz2023}.

\section{Results}\label{sec:results}
After the set-up (\S\,\ref{sec:grids}), we follow the branch of paired orbits and find that it snakes (\S\,\ref{sec:snake}), determine which of the coexisting states attract the jet and how it drifts between them (\S\,\ref{sec:triple}), and test whether the bifurcation diagram survives refinement and a change of code (\S\,\ref{sec:conv}).

\subsection{Set-up and diagnostics}\label{sec:grids}
Table~\ref{tab:grids} lists the discretisations.
The finite-volume grid L1 is used for continuation, and the finer grid L0 and Nek5000 test the convergence.
Time marching on L1 takes 504 steps per forcing period.

\begin{table}
\centering
\caption{Discretisations on the domain $40\times5$ in $z\times r$ and their thresholds, with the number of unknowns of a paired orbit.
$\Delta z$ and $\Delta r$ hold for $z<25$ and $0.2<r<0.9$ and grow outside.
Reference: \citet{ShaabaniArdali2019}, by Floquet analysis.}
\label{tab:grids}
\small\setlength{\tabcolsep}{4.5pt}
\begin{tabular}{lcccccccc}
\toprule
& & & & \multicolumn{2}{c}{time-spectral, $N=14$} & \multicolumn{2}{c}{time-spectral, $N=26$} & untruncated \\
grid & cells & $\Delta z$ & $\Delta r$ & unknowns & $\Rey_c$ & unknowns & $\Rey_c$ & $\Rey_c$ \\
\midrule
L1 & 103\,452 & 0.04 & 0.01 & $4.3\times10^6$ & 1387.66 & $8.1\times10^6$ & 1393.72 & 1393.85 \\
L0 & 324\,280 & 0.02 & 0.005 & $13.6\times10^6$ & 1362.96 & $25.3\times10^6$ & 1373.87 & 1373.99 \\
Reference & \multicolumn{3}{l}{17\,600 elements, 64 points} & & & & & 1371 \\
Nek5000 & \multicolumn{3}{l}{4800 elements, order 5} & & & & & 1371.83 \\
\bottomrule
\end{tabular}

\end{table}

From here on $T$ is the forcing period.
The orbit of \S\,\ref{sec:methods} then has period $T$ for the unpaired street and $2T$ for a paired state, and the period doubling lies where a multiplier of the unpaired orbit crosses $-1$.
Unpaired orbits use $N=7$ instants and paired orbits $N=14$ unless stated otherwise.
For a paired orbit an even $N$ makes the shift by $T$ an exact permutation of the samples, and an odd $N/2$ keeps the Nyquist frequency off the forcing harmonics.

The unpaired orbit at $\Rey=2000$ has a Floquet multiplier of $-1.1550$ on L1, against $-1.1577$ in our Nek5000 set-up and $-1.17$ in \citet{ShaabaniArdali2019}, so the three discretisations agree on the instability of the unpaired street.
Refinement shifts the onset (\S\,\ref{sec:conv}), so each $\Rey-\Rey_c$ refers to the threshold of its own discretisation.

What distinguishes a paired state from the unpaired street is its subharmonic part, the odd harmonics of $\omega/2$, which vanish on every $T$-periodic orbit.
The size of this part is the pairing amplitude
\begin{equation}
\Amp=\|\boldsymbol{q}_{\mathrm{odd}}\|\,/\,\|\boldsymbol{q}'_{T}\|,
\label{eq:amp}
\end{equation}
where $\boldsymbol{q}_{\mathrm{odd}}$ is the subharmonic part, $\boldsymbol{q}'_{T}$ the fluctuation of the unpaired orbit about its mean at $\Rey=1400$, just above $\Rey_c$, and the norm the volume-weighted r.m.s. velocity.
This amplitude is the order parameter of the period doubling.
The position of this part gives the pairing location
\begin{equation}
z_p=\operatorname*{arg\,max}_z\; e_{\mathrm{odd}}(z),
\label{eq:zp}
\end{equation}
where $e_{\mathrm{odd}}(z)$ is the kinetic energy of the subharmonic part per unit length in $z$, averaged in time.
The subharmonic part of a paired orbit also provides $\boldsymbol{\phi}$ in the amplitude continuation and the direction fixed in shooting, with the continuation parameter $\mu=s\Rey$ and $s=0.01$.
The initial $\boldsymbol{\phi}$ is the critical mode, here extracted from the late linear decay of a time-marching run below $\Rey_c$.

In time-marching runs $z_p$ is estimated from the first and third harmonics of $\omega/2$ over successive $2T$ windows, and the growth of pairing is followed by the kinetic energy $e_{\mathrm{sub}}$ at $\omega/2$, integrated over $z<3$.
Nek5000 runs use the forced-jet case of nekStab and are seeded by rescaling the subharmonic part of a paired state near the inlet.
Candidate periodic states are identified where the growth rate of $e_{\mathrm{sub}}$ changes sign as this seed amplitude is varied.

\subsection{A snaking branch of paired orbits}\label{sec:snake}
\begin{figure}
\centering
\includegraphics[width=\linewidth]{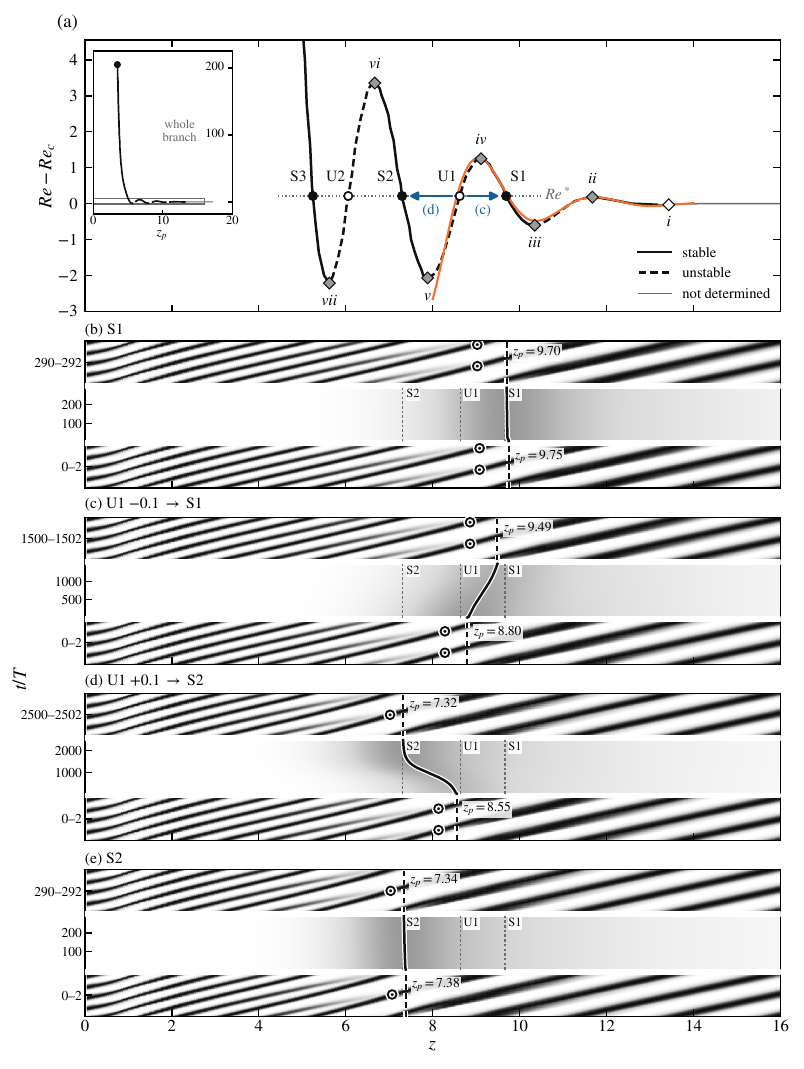}
\caption{(a) Paired branch on L1 at $N=14$.
$\Amp$ increases to the left.
Circles mark the five states at $\Rey^*$ (dotted line) and diamonds the extrema i--vii.
Arrows show drift from U1 downstream towards S1 (c) and upstream towards S2 (d).
Stability is marked as in figure~\ref{fig:cut}.
Orange, the fit (\ref{eq:swing}).
The inset shows the full branch.
(b--e) Time marching at $\Rey=1394.16$, 0.31 above the time-marching threshold on L1, from the $N=26$ orbits of S1, U1 and S2, with U1 displaced by $\varepsilon=-0.1$ in (c) and $+0.1$ in (d).
Time runs upwards.
The first and last $2T$ windows, each shown twice, track rings by the peak positive azimuthal vorticity over $0.25<r<1.2$.
Circles mark merger at $z_m$ and dashed lines mark $z_p$.
The middle strip shows subharmonic energy and $z_p(t)$ on a compressed time scale.
Thin dashed lines mark estimated front positions.}
\label{fig:snake}
\end{figure}

Figure~\ref{fig:snake}(a) shows that the paired branch snakes: as the front moves upstream, $\Rey$ oscillates about $\Rey_c$.
The branch leaves the unpaired street almost vertically near onset (figure~\ref{fig:cut}a) and then turns at a sequence of extrema, i to vii.
Successive maxima or successive minima are 2.3--2.6 diameters apart from ii onwards, close to the local paired wavelength of 2.1--2.3, so that each full oscillation adds one merged ring to the paired street.

These oscillations grow as the front moves upstream: the swing in $\Rey$ increases from 0.21 between i and ii to 5.6 between vi and vii, beyond which $\Rey$ rises monotonically.
The swings follow
\begin{equation}
\Rey-\Rey_c\approx B\,\mathrm{e}^{-\alpha z_p}\cos(kz_p+\varphi),
\label{eq:swing}
\end{equation}
for $8\lesssim z_p\lesssim14$, with $\alpha=0.73$ and $k=2.36$.
This empirical fit overestimates the swings further upstream (figure~\ref{fig:snake}a).
Upstream of the front the flow follows the linear subharmonic wave, and fits over single spatial periods give the swings $0.91\pm0.04$ times the wavenumber of this wave.

Because the branch snakes, every line of constant $\Rey$ in the coexistence interval, between minimum vii and maximum vi, crosses it more than once, and stable and unstable states appear to alternate along it.
We label the paired states on such a line S (stable) or U (unstable), numbered from downstream.
The line $\Rey^*=\Rey_c+0.21$ meets five of them: three stable states, S1 to S3, alternating with two saddles, U1 and U2.
The line $\Rey_c-0.30$ meets a sixth, P1, a saddle downstream of S1 that separates S1 from the unpaired street, which is also stable there (figure~\ref{fig:cut}).
Time marching confirms that S1, S2 and S3 attract nearby states and that U1 and U2 repel them (\S\,\ref{sec:triple}).
Between these states, stability is inferred by assuming that one real multiplier crosses $+1$ at each simple fold and that no other multiplier crosses the unit circle between folds, and the segment from onset to i is left unclassified.

\subsection{Coexistence and slow drift}\label{sec:triple}
The stable states persist in time marching, above and below the threshold.
Runs from S1 and S2 just above the threshold keep the front where it started (figure~\ref{fig:snake}b,e).
In each run the trailing ring of a pair loses its separate vorticity maximum at a fixed merger location $z_m$, 0.3--0.7 diameters upstream of $z_p$.
At $\Rey-\Rey_c=-0.30$ the unpaired street is linearly stable, yet fronts started near S1, S2 and S3 settle, with multipliers of 0.992--0.997 from exponential fits to $z_p(t)$.

The rings merge in a few periods, yet the location of successive mergers can drift for thousands of periods when the front starts near a saddle (figure~\ref{fig:snake}c,d).
We displace U1, the saddle between S1 and S2, along the branch tangent by $\varepsilon=\pm0.1$, in units of the mean distance from U1 to S1 and S2.
With $\varepsilon=-0.1$ the front moves downstream towards S1, and with $\varepsilon=+0.1$ upstream to S2.
Opposite perturbations of U2, the next saddle upstream, likewise lead towards S2 and S3.
Each saddle thus appears to separate the basins of its two stable neighbours, and leaving it takes thousands of periods.

The unstable Floquet mode of U1 at $\Rey^*$ is almost parallel to the branch tangent (absolute direction cosine 0.9997 in the volume-weighted velocity norm), so that it displaces the existing front towards one of the two neighbouring stable states.
This mode grows slowly: its multiplier over $2T$ is 1.004 in the time-spectral problem and by shooting for U1, an e-folding time of about 500 periods.

The drift reported by \citet{ShaabaniArdali2019} recurs in Nek5000: none of our weakly seeded runs settled within $300T$ at the three $\Rey$ where they observed it.
The subharmonic energy grew slowly at 1372 and 1375, inside the coexistence interval above the Nek5000 threshold of 1371.83 (\S\,\ref{sec:conv}).
At 1360, well below the interval, it decayed by about 0.9\,\% per period, so slow decay towards the unpaired street can also produce a long transient.

An independent code, Nek5000, recovers S1, U1 and S2.
At $\Rey=1371.8$, 0.03 below the Nek5000 threshold, seven seed amplitudes bracket three zeros of the energy growth rate.
Runs started at these zeros are periodic to within $2\times10^{-5}$ in velocity.
Supplementary movie 1 compares these fields with S1, U1 (labelled U in the movie) and S2 at $\Rey^*$.
Arnoldi iteration about the Nek5000 states gives multipliers of 0.9971 for S1, 1.0050 for U1 and 0.9934 for S2, so Nek5000 and our solver agree on which states attract.

\subsection{Convergence of the bifurcation diagram}\label{sec:conv}
\begin{figure}
\centering
\includegraphics[width=\linewidth]{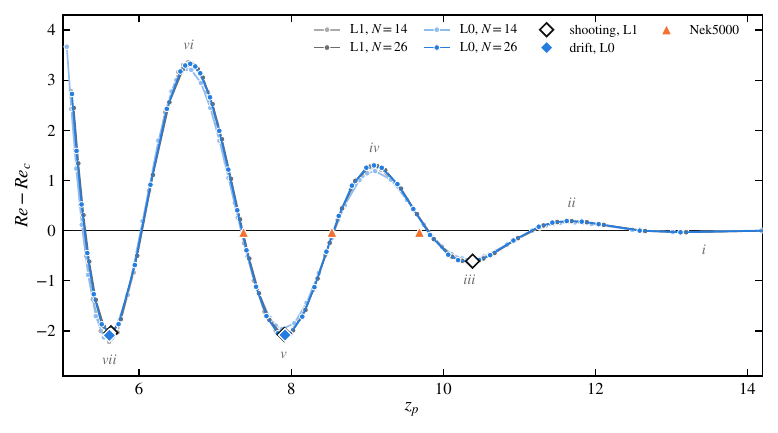}
\caption{The same 51 orbits recomputed on four discretisations, each relative to its onset, which is read from the orbit nearest the downstream end of the branch.
Open diamonds denote L1 minima estimated by shooting and filled diamonds L0 minima inferred from front drift.
Triangles mark the last $2T$ windows of the three $60T$ Nek5000 runs.}
\label{fig:conv}
\end{figure}

Refinement, however, shifts $\Rey_c$ by more than the entire coexistence interval, which raises the question whether the folds survive on a finer discretisation.
To test this, 51 orbits of the L1 branch were interpolated to $N=26$ on L1, and to $N=14$ and 26 on L0.
Each orbit was then converged with $\Rey$ free, at fixed projection onto the odd part of the interpolated orbit.
All four curves retain seven extrema and six paired intersections at $\Rey-\Rey_c=-0.30$ (figure~\ref{fig:conv}), so the folds survive.

Each refinement translates the diagram in $\Rey$ (table~\ref{tab:grids}) without changing its shape.
Relative to onset the extrema move by at most 0.18 in $\Rey$ and 0.05 diameters in $z_p$, and L1 and L0 agree to within 0.03 in $\Rey$ at $N=26$.

Time marching, which has no temporal truncation, gives the same minima as the branches at $N=26$.
The time-marching threshold $\Rey_c$ comes from the growth rate on the unpaired orbit and exceeds the onset at $N=26$ by less than 0.14 on L1 and on L0 (table~\ref{tab:grids}).
Minima iii, v and vii on L1, estimated by shooting, agree with the branch at $N=26$ to within 0.01 in $\Rey-\Rey_c$, and v and vii on L0, estimated from the zero of the local drift rate, to within 0.03.
Paired states therefore extend about 0.15\,\% below onset on L1 and on L0.

The Nek5000 threshold, 1371.83, comes from a linear fit of the growth rate of $e_{\mathrm{sub}}$ against $\Rey$ in three weakly seeded runs, corrected for the offset of the branch from onset, which is below 0.03 there.
The time-marching threshold lies 1.6\,\% above it on L1 and 0.16\,\% above it on L0, so the finer grid approaches the spectral-element result.
Relative to the Nek5000 threshold, U1 and S2 agree with all four branches to within 0.03 diameters, and S1 lies about 0.1 upstream, probably because its run still drifts slowly downstream.

\section{Discussion and conclusions}\label{sec:discussion}
The period doubling of the forced jet gives rise to a snaking branch of paired orbits.
As a result, at fixed forcing and Reynolds number the jet can sustain pairing at several locations or remain unpaired.
The slow mode of a paired state displaces the front between the two vortex streets, and its long time scale helps explain why a run of hundreds of periods can leave the eventual pairing location unresolved.
For computations near the threshold, this suggests comparing discretisations at equal $\Rey-\Rey_c$ rather than equal $\Rey$, and starting runs from more than one paired state.

Successive maxima of $\Rey$ along the branch are about one paired wavelength apart, as are successive minima, which suggests that the phase of the vortex street influences where the front comes to rest.
In classical homoclinic snaking, two fronts lock to a periodic pattern \citep{Pomeau1986} and the folds stay within a band of fixed width \citep{BurkeKnobloch2006,BurkeKnobloch2007,Knobloch2015}, as in plane Couette flow \citep{Schneider2010}.
Here a single front joins two developing streets, and the swings shrink exponentially with its distance from the nozzle (\ref{eq:swing}), which resembles the collapsed snaking of a dragged meniscus \citep{Tseluiko2014}.
In a model of pattern formation, a front likewise locks at several distances from a moving trigger \citep{GohScheel2016}.
The nozzle may play this part in the jet, but the spacing of the folds alone cannot tell locking to the vortex street from feedback to the nozzle, which has been invoked for the transitions of forced jets \citep{BrozeHussain1996}.
In the wakes studied by \citet{PierHuerre2001}, by contrast, a front forms at one station, that of marginal absolute instability.
The computed coexistence interval applies to the domain used here and by \citet{ShaabaniArdali2019}; tests on a coarser grid show weaker swings in a wider domain.
The pinning strength in an unbounded jet, its dependence on the forcing and the stability of the paired states to azimuthal disturbances remain to be determined.

\paragraph*{Use of AI.}
Claude (Anthropic, model Claude Opus 5.5, accessed through Claude Code, \url{https://claude.com/claude-code}) was used in December 2026 to help write and test the simulation, analysis and plotting code, to set up computations, to search the literature, and to draft and edit the text.
OpenAI Codex (models GPT-6 and GPT-6.3, \url{https://openai.com/codex/}) was used in December 2026 to review and edit code, to search the literature, to check citations and numerical results, and to edit the text.
All data come from the computations described in \S\S\,\ref{sec:methods} and \ref{sec:results}, and the figures were plotted from these data; no image was generated by AI.
The author reviewed the code, results, references and text, and takes full responsibility for the content.

\paragraph*{Funding statement.}
This research received no specific grant from any funding agency, commercial or not-for-profit sectors.

\paragraph*{Competing interests.}
The author reports no conflict of interest.

\paragraph*{Author ORCID.}
Sicheng He, \url{https://orcid.org/0000-0003-1307-4909}.

\end{document}